\documentclass[11pt,a4paper]{article}
\usepackage[T1]{fontenc}
\usepackage[utf8]{inputenc}
\usepackage{lmodern,amsmath,amssymb,mathtools,bm,graphicx,booktabs,array,tabularx}
\usepackage[margin=25mm]{geometry}
\usepackage[numbers,sort&compress]{natbib}
\usepackage[hidelinks,hypertexnames=false]{hyperref}
\usepackage{microtype}
\allowdisplaybreaks
\title{A two-field Gibbs theory of quaternionic orientational order and defect condensation in glass formation}
\author{Caroline Gorham Holden$^{1,*}$ \and Ahmed Farag Ali$^{2,3}$}
\date{11 December 2026}
\begin{document}
\maketitle
\begin{center}\small
$^1$Independent Researcher, Denver, CO, United States of America\\
$^2$Essex County College, 303 University Ave, Newark, NJ 07102, United States of America\\
$^3$Department of Physics, Faculty of Science, Benha University, 13518 Benha, Egypt\\
$^*$Corresponding author: \href{mailto:caroling@alumni.cmu.edu}{caroling@alumni.cmu.edu}\\
\href{mailto:aali29@essex.edu}{aali29@essex.edu}
\end{center}
\begin{abstract}
We formulate the thermodynamic core of a quaternionic crystal--glass theory. The orientational variable is an SO(3) rotor $q\in SU(2)$, $q\sim -q$, with coherent amplitude $\rho $. The rotor stiffness is retained, so disclinations enter as failures of smooth orientational continuation rather than as scalar defects inserted after the fact. A glass is not obtained by integrating out a dilute defect gas, which gives only an ordered-side fugacity correction. The glass basin is instead represented by a second field $\Phi $, defined as the frozen part of the orientational holonomy: the disclination charge threading a loop is the conjugacy class of the loop holonomy in the binary point group $\widetilde H$, proliferation of disclinations is the area law of the orientational Wilson loop, and $\Phi $ is the Edwards--Anderson amplitude of that holonomy, nonzero only when it is frozen. This separates the glass from a liquid, where the holonomy is equally random but not frozen, and from a defect density, which is nonzero in every phase. We construct a two-field Gibbs functional with competing crystal $(\rho\ne0,\Phi=0)$ and glass $(\rho\simeq0,\Phi\ne0)$ saddles. The order of the transition follows from the quartic coupling matrix: strong positive repulsion between $\rho $ and $\Phi $ gives a first-order boundary, weaker coupling permits a mixed/frustrated regime. The holonomy charge coincides with the Burgers circulation of the nonaffine displacement field in the torsion sector and differs from it in the curvature sector; in the Riemann--Cartan description of the defect density, disclinations source curvature and dislocations source torsion. The freezing of $\Phi $ follows from the rearrangement barrier $\sigma _{\mathrm{ws}}$ that the functional itself defines. The theory outputs the defect correlation length, the rearrangement barrier and the bulk saddle scale required by the companion transport manuscript, without claiming that thermal conductivity follows from thermodynamics alone.
\end{abstract}
\noindent\textbf{Keywords:} vitrification, orientational order parameter, Gibbs theory, topological defects, quantum phase transition\par

\begin{center}\footnotesize Published in \textit{J. Phys.: Condens. Matter} \textbf{38} (2026) 495703.\\
\href{https://doi.org/10.1088/1361-648X/aec4b0}{doi:10.1088/1361-648X/aec4b0}.\\
Copyright 2026 The Authors. Published by IOP Publishing Ltd. This reconstructed manuscript is distributed under the \href{https://creativecommons.org/licenses/by/4.0/}{CC BY 4.0 license}.\end{center}

Our proposed quaternionic-order framework \cite{ref1} suggests that crystalline and glassy solidification can be described in one orientational-defect language: crystals arise when misorientational defects bind and long-range orientational coherence survives, while glasses arise when defects remain frustrated and proliferated. That phenomenology is useful, but it is not yet a Gibbs theory. A transport theory cannot be built on words such as `defect condensation' or `dual glass' unless the competing basins, their curvatures, and their interfacial barriers are defined by an explicit free-energy functional.

This manuscript is deliberately narrower than a general theory of glass formation. Quaternionic and bond-orientational descriptions of local order, disclination descriptions of glasses, geometric frustration, and random-first-order-transition ideas all have substantial antecedents \cite{ref2,ref3,ref4,ref5,ref6,ref7,ref8,ref9,ref10,ref11}, as do the two-order-parameter model of Tanaka \cite{ref12,ref13} and the displacement-field topology of Baggioli and Zaccone \cite{ref14,ref15}; sections 2 and 7 state where the present construction coincides with these and where it does not. The contribution here is to reorganize those ingredients into a minimal Gibbs functional whose parameters can be handed to a thermal-transport derivation. This is why we do not retain long qualitative sections on thermal conductivity or low-temperature tunneling systems. Those topics matter only after the thermodynamic quantities are fixed.

The main result is a two-field theory. The crystalline amplitude $\rho $ describes coherent orientational order. The second field $\Phi $ is the frozen part of the orientational holonomy, the Edwards--Anderson amplitude of a topological field (section 3); it is nonzero in a glass, zero in a crystal, and zero in a liquid. A one-field theory $G(\rho )$ can describe how rare defects renormalize a crystal; it cannot, by itself, represent a glass.

This paper fixes the equilibrium framework and nothing else: the orientational manifold (section 1), the topological object and how it relates to the displacement-field defects of the recent literature (section 2), the frozen-holonomy order parameter and the two-field Gibbs functional (sections 3 and 4), why the second saddle is a glass (section 6), and the quantities a transport theory needs from thermodynamics, $\xi _{\mathrm{def}}$, $\sigma _{\mathrm{ws}}$ and the bulk saddle scale (section 9). The published foundation article supplies the quaternionic-defect language \cite{ref1}. The companion paper \cite{ref16} takes the thermodynamic quantities and does the relaxation and transport. The comparison with other topological and nonaffine theories is made here once and is not repeated there. Keeping the thermodynamic construction separate from transport prevents the endpoint mobility factor of the companion transport study from becoming an unconstrained fitting ansatz.

\section{Orientational order and the physical SO(3) projection}

The microscopic orientational variable of an atomic or molecular cluster is a physical rotation in SO(3). It is often convenient to lift this variable to the simply connected double cover SU(2), so we write

\begin{equation}
q(x)\in SU(2),\qquad q\sim -q.
\tag{1}\label{eq:1}
\end{equation}

The identification is not optional. Antipodal unit quaternions represent the same physical rotation. In the coarse-grained classical and thermal theory used here, this projection keeps the physical integer-rotation sector. Molecule-specific nuclear-spin statistics and detailed rotational spectra are outside the scope of the present Gibbs theory.

In a specific material the local motif usually has its own point symmetry. Thus the most precise order-parameter space is not the free rotor alone, but the rotor modulo the discrete symmetry group of the motif. If $H\subset SO(3)$ is the point group of the locally preferred cluster and $p:$ SU$($2$)\to $SO(3) is the double-cover projection, define the binary lift $\widetilde H=p^{-1}(H)\subset SU(2)$. The local orientational manifold is then

\begin{equation}
M_q=SU(2)/\widetilde H\simeq SO(3)/H.
\tag{2}\label{eq:2}
\end{equation}

This notation avoids double counting the $Z_{2}$ rotor identification: the full lift $\widetilde H$ already contains $\{\pm1\}$. The generic notation $q\sim -q$ is therefore the universal rotor projection, while $H$ carries the material-dependent molecular or crystalline identifications. This distinction is important because the allowed disclination classes are fixed by the actual quotient space rather than by the covering group alone.

A crystal has a compact translational phase sector that may be represented by a three-torus $T^{3}$, reflecting lattice periodicity; the glass does not retain it. The crystal--glass change is a loss of global translational periodicity together with the freezing of the orientational holonomy defined in section 2; the thermodynamic order of the transition is determined in section 5 by the quartic coupling matrix.

The coherent orientational order parameter is

\begin{equation}
\Psi(x)=\rho(x)q(x),\qquad \rho\geq0,
\tag{3}\label{eq:3}
\end{equation}

where $\rho $ measures the amplitude of long-wavelength orientational coherence. It is not a measure of whether local motifs exist: a glass may retain strong local orientational structure while having $\rho\simeq0$ after coarse graining because the orientations do not propagate coherently through the sample. Crystallization corresponds to the selection and propagation of compatible orientations across space. Disclinations and related misorientation defects obstruct that compatibility. On the crystal side they are dilute or bound; on the glass side they proliferate.

The amplitude $\rho $ alone does not carry the full orientational mechanics. The long-wavelength theory must also include the cost of twisting the rotor field itself. In the simplest isotropic reduction this cost

\begin{equation}
\begin{aligned}G_q&=\int d^3x\,f_q,\\ f_q&=\frac{K_q}{2}\rho^2\operatorname{Tr}[(\nabla q)^\dagger(\nabla q)]\end{aligned}
\tag{4}\label{eq:4}
\end{equation}

or, equivalently, the corresponding covariant expression written with an SO(3) orientational connection. Here $K_{q}$ is the stiffness of the coherent orientational sector: because this term is multiplied by $\rho ^{2}$, it penalizes spatial twists only where a long-wavelength coherent orientation can be defined. It is the field-theoretic reason that a smooth crystal can transmit orientation across the sample, whereas a glass contains incompatible rotations whose continuation through $M_{q}$ requires disclinations, dislocations, or both. The scalar $\Phi $ introduced in section 3 is therefore not a substitute for $q$; it is the frozen part of the holonomy of the orientational connection, which cannot be globally flattened once disclinations proliferate. Local orientational rigidity that survives in a glass is represented after coarse graining by defect-core energies, $K_{\Phi }$, and $\Phi $, not by a globally coherent $q$ stiffness.

$\Phi (\mathbf{x})\geq0$ is a scalar amplitude, not an independent microscopic field; its definition requires the holonomy of section 2 and is given in section 3. The minimal thermodynamic dictionary is

\begin{equation}
\rho\ne0,\ \Phi=0\quad\text{crystalline orientational coherence,}
\tag{5}\label{eq:5}
\end{equation}

\begin{equation}
\rho\simeq0,\ \Phi\ne0\quad\text{glass,}
\tag{6}\label{eq:6}
\end{equation}

\begin{equation}
\rho\ne0,\ \Phi\ne0\quad\text{mixed or frustrated regime, if stable,}
\tag{7}\label{eq:7}
\end{equation}

\begin{equation}
\rho=0,\ \Phi=0\quad\text{liquid.}
\tag{8}\label{eq:8}
\end{equation}

Equation~\eqref{eq:7} is included deliberately. The theory must not assume that crystal and glass exclude each other. Exclusion is a result of the coupling constants. Equation~\eqref{eq:8} is the trivial saddle of the functional and is the liquid: disclinations are proliferated there as in the glass, but nothing is frozen (section 6).

\section{Where the topology resides}

The topology of the theory lives in the orientational connection, and nowhere else. Take two neighboring motifs and the rotation $g_{ij}=q_i^{-1}q_j$ between them, lifted with the smallest angle. That lift is unique as long as the misorientation stays below $\theta_c=\theta_{\rm min}/2$, half the smallest rotation in $H$ ($36^\circ$ for an icosahedral motif, $45^\circ$ for a cubic one). Multiply the $g_{ij}$ in order around a closed loop $C$. The product $h_{C}$ lies in $\widetilde H$, is defined up to conjugation, and its class $[h_{C}]$ is the disclination charge threading the loop. This is Mermin's classification of line defects by $\pi _{1}(M_{q}) =\widetilde H$ \cite{ref2}, applied to the lattice. Writing $h_C=\exp(\frac{i}{2}\Omega\hat{\mathbf n}\cdot\boldsymbol\sigma)$ gives the Frank angle $\Omega $ and axis $\hat{\mathbf n}$. The charge is a rotational holonomy. It takes values in a finite non-abelian group and it composes by group multiplication, which is why disclinations fuse, split and entangle rather than simply add: lines of classes $[a]$ and $[b]$ enclosed together carry $[ab]$; a line of class $[ab]$ may split into $[a]$ and $[b]$; a line can end only on a line of its inverse class, on a boundary, or on a point texture; and two lines whose classes do not commute cannot cross without leaving a line of class $[aba^{-1}b^{-1}]$ behind \cite{ref17}. For an icosahedral motif $\widetilde H$ is the binary icosahedral group, which is perfect: its commutator subgroup is the whole group, so entanglement is generic. The conserved quantity is $[h_{C}]$ for any loop $C$, invariant under deformations of $C$ that cross no line. Where neighboring misorientations exceed $\theta _{c}$ the bond rotation is ambiguous and no charge can be assigned; that is not a defect of the construction but the statement that orientational connectivity is lost at that scale, and in section 3 it reappears as the area law.

It is not the Burgers circulation $\mathbf b=-\oint_C d\mathbf u^{\rm NA}$ of the nonaffine displacement field, which Baggioli and Zaccone have used to identify dislocation-like defects in deforming glasses \cite{ref14,ref15}. That object is abelian and translational, and it is defined on the deformation response. The holonomy is non-abelian and rotational, and it is defined on the undeformed structure. The two are related through the Riemann--Cartan dictionary of section 3, and the relation is specific. A finite Burgers circulation is torsion, as its authors say \cite{ref14}. The holonomy sources curvature. A dislocation is a bound disclination dipole \cite{ref7}. So the torsion sector of this theory overlaps with the displacement-field description, the curvature sector does not, and the two descriptions are complementary in the plain sense that one is built on the deformation field and the other on the static orientational field. Their own remark that rotations are subsumed by translations except in Cosserat media \cite{ref15} locates the present theory exactly: it is the orientational sector that their Goldstone counting omits. Table~\ref{tab:1} states the correspondence.

In a simulation the construction is operational. Assign $q_{i}$ per motif by template matching to the preferred cluster and record $H$; form $g_{ij}$ on the neighbor network with the minimal-angle lift, flagging bonds with $\theta _{ij}\geq \theta _{c}$; $\rho $ is $|\langle q\rangle _{\ell }|$ over coarse-graining cells with the $\pm $ and $\widetilde H$ identifications; $[h_{C}]$ is the ordered product around elementary and larger loops. What to do with $[h_{C}]$ is the subject of the next

\begin{table}[htbp]\centering\small
\caption{Correspondence between the displacement-field defects of \cite{ref14,ref15} and the disclinations of the present theory.}
\label{tab:1}
\begin{tabularx}{\linewidth}{@{}lXX@{}}\toprule
 & Displacement-field defect & Present disclination\\\midrule
Field & $\mathbf u^{\rm NA}$ under strain & static rotor $q$\\
Invariant & $\mathbf b=-\oint d\mathbf u^{\rm NA}$ & $[h_C]$, holonomy class\\
Group & $\mathbb R^3$ (abelian) & $\widetilde H$ (finite, non-abelian)\\
Geometry & torsion & curvature; torsion via dipoles\\
Lives in & deformation response & undeformed structure\\
Relaxation & broken two-form, rate $\Omega$ & line crossing of $C$; $\Gamma_{\rm ws},\tau_\xi$\\
Order parameter & $|\mathbf b|$ & $\Phi$ (frozen holonomy)\\\bottomrule
\end{tabularx}\end{table}

section. In two-dimensional orientational models such as that of Shintani and Tanaka \cite{ref18} the manifold is $S^{1}/Z_{n}$, the holonomy is abelian, and the same recipe applies.

\section{Defect density, proliferation and the frozen order parameter}

The phrase `emergent geometry' is useful only if it is kept material and non-gravitational. In the geometric theory of defects, dislocations and disclinations are represented by Riemann--Cartan geometry: torsion is associated with Burgers-vector density, and curvature is associated with Frank-vector or rotational-defect density \cite{ref19}. Thus the defect density can be given a sharper meaning than an abstract scalar. Three quantities must be kept apart in what follows: a defect density $\Phi _{\mathrm{dens}}$, which is nonzero in every phase with defects; a Wilson-loop string tension, which diagnoses proliferation and is nonzero in glass and liquid alike; and the order parameter $\Phi $, which diagnoses freezing and is nonzero only in the glass. This is not pedantry. A density is a slow variable, not an order parameter, and `condensation' has a precise meaning that a density does not carry.

Let $R^a{}_{bij}$ denote the curvature of the orientational connection and $T^{a}_{ij}$ the torsion of the material coframe. After coarse graining over a length $\ell $ large compared with a defect core but small compared with macroscopic dimensions, we define the density amplitude scale, up to material-dependent normalization by core and elastic scales, as

\begin{equation}
\Phi_{\rm dens}^2\sim\langle\operatorname{Tr}R_{ij}R^{ij}\rangle_\ell+\chi_T\langle T^a{}_{ij}T_a{}^{ij}\rangle_\ell.
\tag{9}\label{eq:9}
\end{equation}

Here $\chi _{T}$ sets the relative weight of torsional and rotational defects. Equation~\eqref{eq:9} should be read as a schematic invariant. For dimensional consistency one may instead define a dimensionless coarse-grained amplitude by

\begin{equation}
\Phi_{\rm dens}^2=A_R\ell^4\langle\operatorname{Tr}R_{ij}R^{ij}\rangle_\ell+A_T\ell^2\langle T^a{}_{ij}T_a{}^{ij}\rangle_\ell,
\tag{10}\label{eq:10}
\end{equation}

where $A_{R}$ and $A_{T}$ are material-dependent dimensionless normalizations. This form separates the physical statement from the choice of units: curvature and torsion both contribute to the defect density, but they need not have the same engineering dimension before coarse graining. The glass side has nonzero coarse-grained defect strength even though it lacks translational periodicity; so does the liquid, which is why $\Phi _{\mathrm{dens}}$ is not the order parameter. This provides a direct connection to geometric-frustration pictures, in which locally preferred order, often discussed through icosahedral motifs, is incompatible with global Euclidean tiling and requires compensating defects \cite{ref4,ref11,ref20,ref21}.

Rather than introduce a separate geometric control parameter, we use equation~\eqref{eq:9} to fold the coarse-grained curvature and torsion content into $\Phi _{\mathrm{dens}}$, which sources the frozen sector by setting the density of lines that pierce a loop. Locally preferred curvature, for example the curvature associated with icosahedral motifs, contributes to the material-dependent normalization of $\Phi _{\mathrm{dens}}$ and to the coefficients of the effective potential below. The point is not to add a gravitational energy; it is to keep the standard defect-geometry statement that rotational defects carry curvature and translational defects carry torsion in the same variables used in the Gibbs functional.

\begin{figure}[htbp]\centering
\includegraphics[width=\linewidth]{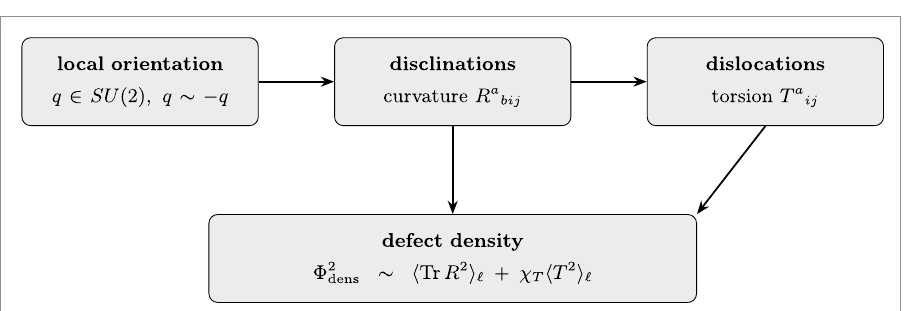}
\caption{Geometric-defect dictionary. Disclinations source curvature $R^a{}_{bij}$, dislocations source torsion $T^{a}_{ij}$, and the defect density $\Phi_{\rm dens}^2\sim\langle\operatorname{Tr}R^2\rangle_\ell+\chi_T\langle T^2\rangle_\ell$ is a coarse-grained scalar measure of the resulting emergent material geometry; it sources, but is not, the frozen order parameter $\Phi $ of equation~\eqref{eq:12}.}
\label{fig:1}
\end{figure}

Figure~\ref{fig:1} summarizes this geometric-defect dictionary. Elasticity--fracton duality provides a useful mobility constraint on this defect sector \cite{ref22}: an isolated disclination cannot generally translate as an ordinary diffusive particle without creating or rearranging dislocations. The companion transport manuscript \cite{ref16} uses this restricted mobility only as a guide to the leading transport ansatz: defect worldsheets can gate vibrational connectivity, but they are not introduced as a new gas of freely diffusing heat carriers.

\subsection{Proliferation: the orientational Wilson loop}

For an irreducible representation $R$ of $\widetilde H$ with character $\chi _{R}$ and dimension $d_{R}$, the normalized Wilson loop $W_{R}(C) =\chi _{R}(h_{C})/d_{R}$ is a class function of the holonomy, gauge invariant and directly measurable. If a loop of area $A_{C}$ is pierced by $N=A_{C}/a_{\perp }$ independent lines whose classes are drawn from a conjugation-invariant distribution $p$ on $\widetilde H$, Schur's lemma gives

\begin{equation}
\langle W_R(C)\rangle=\lambda_R^N=e^{-\sigma_R A_C},\qquad\lambda_R=\frac1{d_R}\sum_{h\in\widetilde H}p(h)\chi_R(h),
\tag{11}\label{eq:11}
\end{equation}

with $\sigma_R=-\ln|\lambda_R|/a_\perp>0$ for every nontrivial $R$ unless $R(h)$ is a scalar for every $h$ in the support of $p$; for $p$ uniform on $\widetilde H$, $\lambda _{R}=0$ and a single piercing randomizes the holonomy. With $a_{\perp }\simeq \xi ^{2}_{\mathrm{def}}$ this is an area law with string tension $\sim \xi ^{-2}_{\mathrm{def}}$ . When disclinations are bound in neutral pairs of separation $d$, interior pairs contribute nothing and $\langle W_R\rangle\simeq e^{-\mu_R L}$ with $\mu _{R}\propto d/a_{\perp }$, a perimeter law. This is 't Hooft's criterion for whether the flux lines of a connection are bound or condensed, applied to the orientational connection; it is the same criterion that separates the superconductor from the superinsulator in the mapping the foundation paper invokes \cite{ref1}. `Condensation' in this paper means exactly this: area law of $W_{R}$. A liquid has it too.

\subsection{Freezing: the order parameter}

What separates a glass from a liquid is time. Define the holonomy autocorrelation $C_C(t)=\langle W_R(C,t)W_R(C,0)^*\rangle$ and

\begin{equation}
\Phi^2\equiv\lim_{t\to\infty}\lim_{N\to\infty}\overline{\left[C_C(t)-|\langle W_R(C)\rangle|^2\right]}_{\ell_C\simeq\xi_{\rm def}}
\tag{12}\label{eq:12}
\end{equation}

with the overline an average over loops of linear size $\ell _{C}$ comparable to $\xi _{\mathrm{def}}$, $R$ the lowest nontrivial representation, and the thermodynamic limit taken first. This is an Edwards--Anderson order parameter \cite{ref23} whose frozen variable is a topological field. In the crystal $h_{C}$ is trivial for large loops and $\Phi  =0$. In the liquid the lines are proliferated but mobile, $W_{R}(C,t)$ decorrelates on the defect correlation time $\tau _{\xi }$, and $\Phi  =0$. In the glass the lines are proliferated and frozen on the observation window, $C_{C}(t)\to |W_{R}|^{2}$, and $\Phi \ne0$. The $\Phi $ that enters the Gibbs functional of section 4 is this quantity, in the way $q$ enters a Landau expansion for a spin glass: as the mean-field amplitude of the frozen variable. The density $\Phi _{\mathrm{dens}}$ of equation~\eqref{eq:10} is retained as the quantity that sets $a_{\perp }$ and hence the string tension; it is not the order parameter and is not what freezes. What freezes it, and why, is section 6.

\section{Minimal two-field Gibbs functional}

The local Gibbs functional is

\begin{equation}
G[\rho,\Phi,q]=\int d^3x\left[\frac{K_\rho}{2}(\nabla\rho)^2+\frac{K_\Phi}{2}(\nabla\Phi)^2+\frac{K_q}{2}\rho^2\operatorname{Tr}[(\nabla q)^\dagger(\nabla q)]+V(\rho,\Phi;T,P,g)\right].
\tag{13}\label{eq:13}
\end{equation}

Here $K_{\rho }$, $K_{q}$, and $K_{\Phi }$ are positive coarse-grained stiffnesses. $K_{\rho }$ penalizes spatial variation of the coherent orientational amplitude, $K_{q}$ is the angular or connection stiffness of the coherent orientational sector, and $K_{\Phi }$ penalizes gradients of the frozen field $\Phi $ of equation~\eqref{eq:12}. The coefficient $K_{q}>0$ is the continuum term that makes spatially incompatible rotations energetically costly and allows disclinations to be interpreted as failures of smooth orientational continuation. The same $K_{\Phi }$ later enters the defect correlation length, equation~\eqref{eq:38}, so it is a thermodynamic stiffness rather than an independent transport fitting parameter. These continuum coefficients should not be identified directly with the rotor scales $J$ and $U$: $J$ measures microscopic orientational alignment, $U$ measures localization or rotor fluctuation strength, and together they define the nonthermal tuning parameter $g=U/J$. In the ordered sector $K_{q}$ is the natural continuum descendant of the microscopic alignment scale $J$, $K_{\rho }$ describes the stiffness of the coherence amplitude, and $K_{\Phi }$ is an emergent defect-sector stiffness.

The local potential is

\begin{equation}
V(\rho,\Phi)=\frac{r_\rho}{2}\rho^2+\frac{u_\rho}{4}\rho^4+\frac{v_\rho}{6}\rho^6+\frac{r_\Phi}{2}\Phi^2+\frac{u_\Phi}{4}\Phi^4+\frac{v_\Phi}{6}\Phi^6+\frac w2\rho^2\Phi^2.
\tag{14}\label{eq:14}
\end{equation}

The sextic terms are retained because they stabilize the functional when an effective quartic coefficient becomes negative. They should not be interpreted as universal coefficients. Equation~\eqref{eq:14} is even in $\Phi $. For an Edwards--Anderson amplitude no symmetry forbids a cubic term, and mean-field spin-glass theories have one; we keep the even form as the minimal model and note that a cubic term would add a first-order route in the $\Phi $ sector alone, on top of which the criterion of section 5 for the $\rho $--$\Phi $ competition still applies. Global stability of the polynomial theory requires positive highest-order coefficients, $v_{\rho }>0$ and $v_{\Phi }>0$, together with the usual boundedness conditions in any mixed direction when sextic terms become relevant. Near the transition the mass terms may be expanded as:

\begin{equation}
r_\rho(T,P,g)=a_\rho(g-g_c)+\alpha_\rho(T-T_{0\rho})-\gamma_\rho P,
\tag{15}\label{eq:15}
\end{equation}

\begin{equation}
r_\Phi(T,P,g)=a_\Phi(g_c-g)+\alpha_\Phi(T-T_{0\Phi})+\gamma_\Phi P.
\tag{16}\label{eq:16}
\end{equation}

These signs describe the usual case in which pressure stiffens orientation by increasing $J$ and therefore decreases $g=U/J$. Materials with anomalous pressure response should be treated by measuring $J(P)$ independently rather than imposing these signs.

\section{Stationary phases and the transition criterion}

The crystalline saddle has $\Phi  =0$ and

\begin{equation}
r_\rho+u_\rho\rho_C^2+v_\rho\rho_C^4=0,
\tag{17}\label{eq:17}
\end{equation}

so that

\begin{equation}
\rho_C^2=\frac{-u_\rho+\sqrt{u_\rho^2-4v_\rho r_\rho}}{2v_\rho}
\tag{18}\label{eq:18}
\end{equation}

when the solution is real and stable. Its Gibbs density is

\begin{equation}
G_C=\frac{r_\rho}{2}\rho_C^2+\frac{u_\rho}{4}\rho_C^4+\frac{v_\rho}{6}\rho_C^6.
\tag{19}\label{eq:19}
\end{equation}

The glass saddle has $\rho =0$ and

\begin{equation}
r_\Phi+u_\Phi\Phi_G^2+v_\Phi\Phi_G^4=0,
\tag{20}\label{eq:20}
\end{equation}

with

\begin{equation}
\Phi_G^2=\frac{-u_\Phi+\sqrt{u_\Phi^2-4v_\Phi r_\Phi}}{2v_\Phi}
\tag{21}\label{eq:21}
\end{equation}

\begin{equation}
G_G=\frac{r_\Phi}{2}\Phi_G^2+\frac{u_\Phi}{4}\Phi_G^4+\frac{v_\Phi}{6}\Phi_G^6.
\tag{22}\label{eq:22}
\end{equation}

The coexistence condition is

\begin{equation}
G_C(T,P,g)=G_G(T,P,g),
\tag{23}\label{eq:23}
\end{equation}

provided both saddles are locally stable.

The required Hessian conditions are explicit. For the crystalline saddle,

\begin{equation}
m_{\rho\rho,C}^2=\left.\frac{\partial^2 V}{\partial\rho^2}\right|_{(\rho_C,0)}=2u_\rho\rho_C^2+4v_\rho\rho_C^4>0,
\tag{24}\label{eq:24}
\end{equation}

\begin{equation}
m_{\Phi\Phi,C}^2=\left.\frac{\partial^2 V}{\partial\Phi^2}\right|_{(\rho_C,0)}=r_\Phi+w\rho_C^2>0.
\tag{25}\label{eq:25}
\end{equation}

For the glass saddle,

\begin{equation}
m_{\Phi\Phi,G}^2=\left.\frac{\partial^2 V}{\partial\Phi^2}\right|_{(0,\Phi_G)}=2u_\Phi\Phi_G^2+4v_\Phi\Phi_G^4>0,
\tag{26}\label{eq:26}
\end{equation}

\begin{equation}
m_{\rho\rho,G}^2=\left.\frac{\partial^2 V}{\partial\rho^2}\right|_{(0,\Phi_G)}=r_\rho+w\Phi_G^2>0.
\tag{27}\label{eq:27}
\end{equation}

These inequalities state physically that each basin must be stable not only along its own amplitude direction, but also against nucleating the competing order parameter.

A possible mixed saddle obeys

\begin{equation}
r_\rho+u_\rho\rho^2+w\Phi^2+v_\rho\rho^4=0,
\tag{28}\label{eq:28}
\end{equation}

\begin{equation}
r_\Phi+u_\Phi\Phi^2+w\rho^2+v_\Phi\Phi^4=0.
\tag{29}\label{eq:29}
\end{equation}

The pure crystal--glass exclusion is therefore not imposed kinematically; it follows only when the mixed solution is unstable or metastable. The trivial saddle $(0,0)$, stable for $r_{\rho },r_{\Phi }>0$, is the liquid of equation~\eqref{eq:8}. Wherever $G_{G}>G_{C}$ the glass saddle is metastable against the crystal, as it must be \cite{ref13}; it is the ground state only beyond the nonthermal point $g_{c}$.

In the quartic limit close to a multicritical point, the mixed saddle is stable only when the quartic matrix is positive definite:

\begin{equation}
w^2<u_\rho u_\Phi.
\tag{30}\label{eq:30}
\end{equation}

\begin{figure}[htbp]\centering
\includegraphics[width=\linewidth]{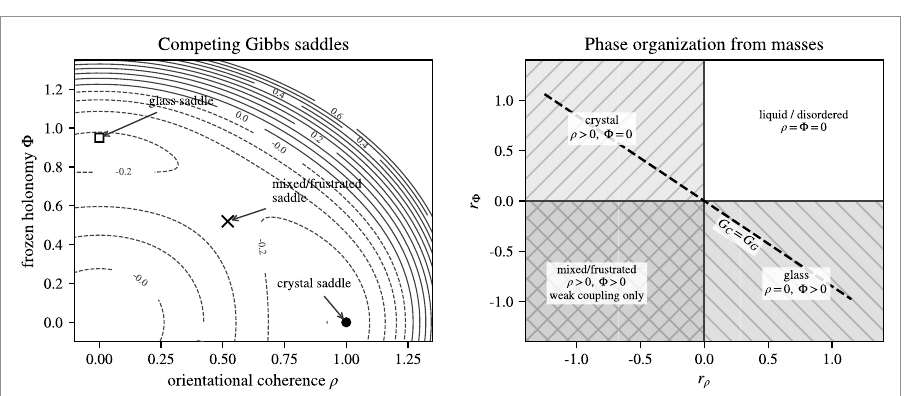}
\caption{Two-field Gibbs structure. Left: illustrative potential with competing crystal and glass saddles in the $(\rho ,\Phi )$ plane. Right: phase organization in the mass plane. A stable mixed/frustrated phase is possible when the quartic matrix is positive definite, $w^{2}<u_{\rho }u_{\Phi }$; for sufficiently strong positive repulsion, $w>\sqrt{u_\rho u_\Phi}$, the crystal and glass exclude each other and a first-order coexistence line is expected.}
\label{fig:2}
\end{figure}

If instead the interfield coupling is repulsive and sufficiently large,

\begin{equation}
w>\sqrt{u_\rho u_\Phi},
\tag{31}\label{eq:31}
\end{equation}

the two ordered states repel each other and the crystal--glass boundary is generically first order. The opposite instability, $w<-\sqrt{u_\rho u_\Phi}$, is an attractive mixed-field instability controlled by the sextic terms rather than by the repulsive bicritical mechanism considered here. This criterion is central. The quaternionic framework does not by itself prove that the transition is first order; first-order behavior follows in the strong-repulsion region of parameter space. Equations~\eqref{eq:30} and (31) are mean-field statements at the level of the quartic matrix. Order-parameter fluctuations, crystal anisotropy, and nonequilibrium arrest can shift or pre-empt this boundary; accordingly, the mean-field criterion should be treated as a controlled organizing approximation rather than as a universal law of vitrification. If either quartic coefficient is driven negative, the sextic terms determine the local topology of the phase diagram and equations~\eqref{eq:30} and (31) should be read only as the positive-quartic bicritical limit. The resulting organization of the two-field landscape is summarized schematically in figure~\ref{fig:2}.

\section{What makes the \texorpdfstring{$\Phi$}{Phi}-saddle a glass}

A static functional does not prove nonergodicity; equation~\eqref{eq:12} is the nonergodicity statement, and what the functional has to supply is why the $\Phi $-saddle freezes. It does. The holonomy of a loop of size $\xi_{\rm def}$ changes only when a disclination line crosses it. In a frozen network that requires a coherent rerouting of orientation over an area $A^{*}\simeq c_{2}\xi ^{2}_{\mathrm{def}}$, and the cost of that event is the rearrangement barrier

$\sigma _{\mathrm{ws}}$ defined in section 9, equation~\eqref{eq:41}, as the domain-wall action from the glass basin toward the $\rho $ saddle. The unfreezing rate is therefore

\begin{equation}
\Gamma_{\rm ws}(T)=\Gamma_0\exp\left[-\frac{\sigma_{\rm ws}A^*-TS_{\rm ws}}{k_BT}\right],
\tag{32}\label{eq:32}
\end{equation}

and the holonomy autocorrelation decays as $C_C(t)-|\langle W_R\rangle|^2\simeq\Phi^2(0)e^{-\Gamma_{\rm ws}t}$. $\Phi $ is strictly nonzero only as $T\to0$, where the zero-temperature transition of the foundation paper at $g_{c}$ is sharp; at finite temperature it is the plateau for $t\ll1/\Gamma _{\mathrm{ws}}$, and the glass temperature on an observation window $\tau _{\mathrm{obs}}$ is set by $\Gamma _{\mathrm{ws}}(T_{g})\tau _{\mathrm{obs}}=1$. The mean-field saddle $(0,\Phi_G)$ of section 5 is the replica-symmetric estimate of that plateau, and the curvature $\partial ^{2}V/\partial \Phi ^{2}$ that defines $\xi _{\mathrm{def}}$ is the restoring force on the frozen amplitude. The freezing scale is thermodynamic: $\sigma _{\mathrm{ws}}$ is computed from $V$ and $K_{\mathrm{eff}}$, not fitted. That an isolated disclination cannot glide freely \cite{ref22} is why the re-routing has to be collective; it is a supporting remark, not the premise.

Two tensions must not be confused. In a phase where lines are proliferated, the equilibrium free energy per unit length of a disclination is non-positive; that is what proliferation means, and equation~\eqref{eq:11} encodes it. The object that carries tension in such a phase is the dual one, a transient sheet of orientational coherence, exactly as the condensed vortices of a superinsulator are tensionless while the electric strings that confine charge are not \cite{ref1}. $\sigma _{\mathrm{ws}}$ is that dual barrier. Vanishing line tension is the criterion for proliferation; $\sigma _{\mathrm{ws}}>0$ is the criterion for freezing.

The rigidity that follows from $\Phi \ne0$ is orientational: the frozen holonomy resists re-routing with barrier $\sigma _{\mathrm{ws}}A^{*}$, and because $\rho =0$ on this saddle there is no orientational stiffness $K_{q}\rho ^{2}$ and no propagating orientational mode at any wave vector. Translational shear rigidity comes from the elastic sector and is not claimed to follow from $\Phi $. The scales are ordered as $a\ll \ell _{\mathrm{core}}< \ell < \xi _{\mathrm{def}}\lesssim (A^{*})^{1/2}\ll L$ in length and $\tau _{\mathrm{vib}}\ll \tau _{\xi }\ll1/\Gamma _{\mathrm{ws}}$ in time, with $\tau _{\xi }$ the correlation time of the fluctuating part of the defect field and $1/\Gamma_{\rm ws}$ the time to change its frozen part; the companion paper \cite{ref16} uses the first two and the present paper the third. Table~\ref{tab:2} collects the three phases. Row for row it maps onto the classification of Baggioli, Landry and Zaccone \cite{ref15} (solid: conserved topological structure; glass: long-lived but relaxing; liquid: rapidly relaxing), with one stated difference: there the glass--liquid distinction is a crossover in the strength of a phase-relaxation rate, here it is the freezing of a dual order parameter. The two are not in contradiction. An Edwards--Anderson freezing is sharp only in the long-time limit; every finite-time observable crosses over.

\section{Relation to other descriptions}

\subsection{Two-order-parameter models}

Equation~\eqref{eq:14} has two competing fields, and so does Tanaka's two-order-parameter model \cite{ref12,ref13}, in which long-range density ordering competes with a short-range bond order $S=Q_{l}$ treated as a scalar.

\begin{table}[htbp]\centering\small
\caption{The three phases. Wilson-loop behavior refers to $\langle W_R(C)\rangle$ at equal time; $\Phi$ is the frozen amplitude of equation~\eqref{eq:12}. A mixed phase with $\rho\ne0$ and $\Phi\ne0$ exists only if $w^2<u_\rho u_\Phi$.}\label{tab:2}
\begin{tabularx}{\linewidth}{@{}llXll@{}}\toprule
 & $\rho$ & $[h_C]$ & $\langle W_R\rangle$ & $\Phi$\\\midrule
Crystal & $\ne0$ & trivial & perimeter & 0\\
Glass & $\simeq0$ & nontrivial, frozen & area & $\ne0$\\
Liquid & 0 & nontrivial, fluctuating & area & 0\\\bottomrule
\end{tabularx}\end{table}

The frustration models of Steinhardt et al \cite{ref3} also have an orientational field, frustrated internally, with crystallization presupposed to be avoided. Tanaka classifies theories of the glass transition by the ordering that drives vitrification \cite{ref13}; on his axis the present construction sits between his model and the frustration models. The variable is orientational, as in the latter. The functional contains the crystallization branch, as in the former. Crystallization is not assumed away.

Three things are shared with Tanaka's model and we say so. Two fields compete and one of them vanishes in the crystal. Pressure enters the two mass terms with opposite signs, equations~\eqref{eq:15}--(16), for the same reason it does in his model. And the glass branch is metastable against the crystal wherever $G_{G}>G_{C}$, which is everywhere short of the nonthermal point $g_{c}$. The differences are in what the fields are. Tanaka's $S$ is a density of local motifs. Here that density is an input: it fixes $H$ and the normalization $A_{R}$ in equation~\eqref{eq:10}. The second field $\Phi $ is the frozen holonomy of section 3, not a density of anything. The coupling is biquadratic, not linear, which is what lets the order of the transition be read from the quartic matrix. And the tensorial character that Tanaka sets aside is kept. That is where the predictions come from that a scalar model cannot make: disclination classes fixed by $\widetilde H$, their non-abelian composition, the immobility of an isolated disclination \cite{ref22}, and the Wilson-loop observable of equation~\eqref{eq:12}. We do not claim the polynomial in equation~\eqref{eq:14} for ourselves; it is generic. The content is in the dictionary and in what follows from it in section 6. The closest simulation to the resulting $(g,T)$ diagram is the frustrated spin liquid of Shintani and Tanaka \cite{ref18}, which produces a plastic crystal, an orientationally ordered crystal and a glass as a nonthermal frustration parameter is turned.

\subsection{Nonaffinity and local inversion symmetry}

Nonaffine displacements do not need topological defects. Milkus and Zaccone showed this directly \cite{ref24}: a crystal with randomly removed bonds has no defect in its static structure and is as nonaffine as a glass, and the softening $G=G_{A}-\Xi \cdot \mathbf{H}^{-1}\cdot \Xi $ follows the inversion-symmetry parameter $F_{\mathrm{IS}}$, not bond-orientational order \cite{ref24,ref25}. We take that result as given. What the present theory adds is a protected subset of the sites that break inversion symmetry. An atom on a disclination core is never an inversion center; neither is an atom at a dislocation. Regions of nontrivial holonomy are therefore regions of low $F_{\mathrm{IS}}$, and they contribute to the nonaffine softening with a coefficient fixed by the core stiffness. The prediction is a correlation, not an identity. Low $F_{\mathrm{IS}}$ is expected wherever $[h_{C}]$ is nontrivial; the converse is not claimed. Nonaffinity is a consequence of broken inversion symmetry in general and of incompatibility in the defect subset. It is not an independent ingredient of the topology. A numerical test needs atomistic data that this work does not use.

\section{The dilute-defect gas is a limit, not the glass}

A dilute gas of defects can be introduced through a density $n_{d}$:

\begin{equation}
G_{\rm dil}(\rho,n_d)=G_0(\rho)+n_d[\epsilon_{\rm core}(P)+\lambda\rho^2]+k_BTn_d\left[\ln\frac{n_d}{n_0}-1\right].
\tag{33}\label{eq:33}
\end{equation}

Minimizing over $n_{d}$ yields

\begin{equation}
n_d^*(\rho)=n_0\exp\left[-\frac{\epsilon_{\rm core}(P)+\lambda\rho^2}{k_BT}\right].
\tag{34}\label{eq:34}
\end{equation}

Substitution gives

\begin{equation}
G_{\rm eff}^{\rm dil}(\rho)=G_0(\rho)-k_BTn_0\exp\left[-\frac{\epsilon_{\rm core}(P)+\lambda\rho^2}{k_BT}\right].
\tag{35}\label{eq:35}
\end{equation}

Equation~\eqref{eq:35} is useful, but it has a limited domain of validity. It describes rare-defect corrections to the ordered side. It becomes uncontrolled when defects are no longer dilute, precisely the regime in which a glass should be represented by $\Phi \ne0$. This is the main reason the two-field functional is required.

Pressure enters the defect fugacity through

\begin{equation}
\epsilon_{\rm core}(P)=\epsilon_{\rm core}(0)+\Omega_{\rm core}P+O(P^2),
\tag{36}\label{eq:36}
\end{equation}

where

\begin{equation}
\Omega_{\rm core}=\frac{\partial\epsilon_{\rm core}}{\partial P}
\tag{37}\label{eq:37}
\end{equation}

is an activation volume. Existing pressure-dependent thermal-conductivity fits can at most determine whether this slope is detectable. If a digitized dataset gives a slope statistically consistent with zero, the correct statement is that the data are compatible with a small activation volume at the available resolution, not that the pressure prediction is confirmed.

\section{Thermodynamic quantities}

The companion transport theory \cite{ref16} requires three equilibrium quantities. First, the defect correlation length on the glass side is

\begin{equation}
\xi_{\rm def}^2=\frac{K_\Phi}{\left.\partial^2 V/\partial\Phi^2\right|_{(0,\Phi_G)}}.
\tag{38}\label{eq:38}
\end{equation}

Using the glass saddle equation, the denominator can be written explicitly as

\begin{equation}
\begin{aligned}\left.\frac{\partial^2 V}{\partial\Phi^2}\right|_{(0,\Phi_G)}&=r_\Phi+3u_\Phi\Phi_G^2+5v_\Phi\Phi_G^4\\&=2u_\Phi\Phi_G^2+4v_\Phi\Phi_G^4.\end{aligned}
\tag{39}\label{eq:39}
\end{equation}

This makes clear that $\xi _{\mathrm{def}}$ is controlled by the curvature of the glass basin, not by an independently chosen transport length.

Second, the local bulk saddle scale is

\begin{equation}
\Delta g_{\rm bulk}=V(\rho_{\rm sad},\Phi_{\rm sad})-V(0,\Phi_G),
\tag{40}\label{eq:40}
\end{equation}

where $(\rho _{\mathrm{sad}},\Phi _{\mathrm{sad}})$ is the lowest saddle on the path out of the glass basin.

Third, and most importantly for thermal transport, the rearrangement barrier $\sigma _{\mathrm{ws}}$ is the domain-wall action per unit area along a path from the glass basin toward the $\rho $ saddle:

\begin{equation}
\sigma_{\rm ws}=\min_\Gamma\int_\Gamma d\ell\,\sqrt{2K_{\rm eff}(\ell)[V(\ell)-V(0,\Phi_G)]}.
\tag{41}\label{eq:41}
\end{equation}

Equation~\eqref{eq:41} is a minimum-path or thin-wall reduction of the full field problem. Its use assumes that the escape from the glass basin is dominated by a slowly varying interfacial profile in the $(\rho ,\Phi )$ plane. If the relevant event is strongly inhomogeneous, strongly anisotropic, or controlled by microscopic core rearrangements, $\sigma _{\mathrm{ws}}$ must be replaced by the corresponding numerically computed instanton or domain-wall action.

Here $\Gamma $ is a path in the $(\rho ,\Phi )$ plane and $K_{\mathrm{eff}}$ is the stiffness projected onto that path. This equation is the bridge between a bulk Gibbs functional and a holonomy-rearranging event: the worldsheet is the Euclidean history of that event, and its cost lies in the coherent sector, not in the equilibrium line tension of the proliferated disclinations, which is non-positive (section 6). A bulk barrier such as equation~\eqref{eq:40} cannot simply be renamed a worldsheet barrier without this conversion. Conversely, if a smooth material has no boundary-spanning topological bottleneck in the relevant frequency window, the transport problem need not sample this barrier at all; the transport construction developed separately \cite{ref16} then sets the topological mobility factor close to unity rather than forcing an activated fit.

The transport manuscript uses equation~\eqref{eq:41} to write the activation barrier

\begin{equation}
F_{\rm ws}^{\ddagger}=\sigma_{\rm ws}A^*-TS_{\rm ws},
\tag{42}\label{eq:42}
\end{equation}

\begin{table}[htbp]\centering\small
\caption{Thermodynamic parameters and their operational meaning.}\label{tab:3}
\begin{tabularx}{\linewidth}{@{}l>{\raggedright\arraybackslash}p{.31\linewidth}X@{}}\toprule
Symbol & Meaning & Experimental or computational handle\\\midrule
$\rho$ & orientational coherence amplitude & orientational correlations, diffraction, local order metrics\\
$\Phi_{\rm dens}$ & defect density, equation~\eqref{eq:10} & nontrivial elementary loops; local-frame Burgers circuits\\
$\Phi$ & frozen holonomy, equation~\eqref{eq:12} & Wilson-loop autocorrelation plateau; decay time $1/\Gamma_{\rm ws}$\\
$K_\rho$ & orientational-amplitude stiffness & elastic/librational stiffness, sound-velocity trends\\
$K_q$ & orientational-connection stiffness & rotor stiffness, orientational correlations, defect-core simulations\\
$K_\Phi$ & frozen-field stiffness & defect correlation length, simulation of defect networks\\
$r_\rho,r_\Phi$ & stability masses & phase boundary, pressure dependence, relaxation trends\\
$w$ & order-defect competition & mixed regime or first-order strength\\
$\epsilon_{\rm core}$ & defect core energy & activation energies, atomistic defect calculations\\
$\Omega_{\rm core}$ & pressure derivative & pressure-dependent raw data with independent uncertainty\\
$\xi_{\rm def}$ & defect correlation length & equation~\eqref{eq:38}; area-law fit of $\langle W_R\rangle$; scattering correlation length\\
$\sigma_{\rm ws}$ & rearrangement barrier & equation~\eqref{eq:41}; holonomy decay, equation~\eqref{eq:32}; transport barrier input\\
$F_{\rm exc}^{\ddagger}$ & excess boundary barrier & endpoint-modified sample relative to endpoint-free reference\\
$E_{\rm end}$ & endpoint binding scale & controlled boundary experiment; not a bulk Gibbs coefficient\\\bottomrule
\end{tabularx}\end{table}

where $A^{*}$ is the critical worldsheet area and $S_{\mathrm{ws}}$ is the entropy of boundary-spanning configurations. The companion transport manuscript \cite{ref16} then normalizes the mobility by an endpoint-free reference, so the experimentally relevant boundary factor is controlled by an excess barrier $F^{\ddagger }_{\mathrm{exc}}=F_{\rm ws}^{\ddagger}-F^{\ddagger }_{0}$. This distinction prevents a smooth homogeneous glass from being assigned a spurious boundary-activation penalty. The same $\sigma _{\mathrm{ws}}A^{*}$ sets the unfreezing rate $\Gamma _{\mathrm{ws}}$ of equation~\eqref{eq:32}; a simulation of the holonomy autocorrelation therefore supplies the endpoint-free scale $\Delta _{\mathrm{eff}}$ of the companion paper independently of any conductivity fit, and conversely a measured $\Delta _{\mathrm{eff}}$ predicts the holonomy relaxation rate.

Close to the nonthermal competition point, these quantities should be understood as renormalized inputs rather than rigid constants. Quantum rotor fluctuations soften the relevant curvature of the glass basin, enlarge $\xi _{\mathrm{def}}$, and replace the bare endpoint-free scale by a crossover quantity $\Delta ^{R}_{\mathrm{eff}}(T,P,g)$. At strictly zero temperature the defect fugacity is a quantum-instanton weight rather than the thermal Boltzmann factor of the dilute-gas limit; at finite temperature the imaginary-time extent cuts off the crossover. The companion transport manuscript therefore uses the nested endpoint-bound law only outside the unresolved quantum-critical fan.

Table~\ref{tab:3} summarizes the parameters that should be determined independently whenever possible. The point is to reduce fitting freedom in the transport manuscript.

\section{Conclusion}

A two-field Gibbs functional provides the minimum equilibrium structure needed for a quaternionic crystal--glass program. It distinguishes long-wavelength orientational coherence from frozen orientational holonomy, gives a criterion for first-order versus mixed behavior, attaches pressure to defect fugacity through an activation volume, and defines the rearrangement barrier needed by transport and by the freezing of the order parameter itself.

The glass side of the quaternionic theory should be treated as a frozen-holonomy saddle, not as a low-amplitude crystal. This requires a second field $\Phi $ in addition to the orientational coherence amplitude $\rho $, and $\Phi $ is an Edwards--Anderson amplitude whose frozen variable is topological. The resulting Gibbs functional is compact enough to be useful and explicit enough to be falsifiable. It identifies the phase structure, the pressure dependence, and the rearrangement barrier that are needed before a quantitative thermal-conductivity theory can be convincing. The decisive test of the framework is not a conductivity fit. It is the holonomy autocorrelation of equation~\eqref{eq:12} in a simulated glass former: zero in the crystal, zero in the liquid, nonzero and decaying at the rate of equation~\eqref{eq:32} in the glass.

We do not claim that glass physics reduces to two scalars, that the glass is a one-field polynomial in $\rho $, or that thermal conductivity follows from equilibrium thermodynamics; heat-current dynamics are treated separately.

\section*{Data availability statement}

No new experimental data were generated in this theoretical study.

The data that support the findings of this study are available upon reasonable request from the authors.

Plotting script for figure~\ref{fig:2} available at: \url{https://doi.org/10.1088/1361-648X/aec4b0/data1}.

\section*{Author contributions}

\noindent\textbf{Caroline Gorham Holden} (\href{https://orcid.org/0000-0002-9135-1003}{ORCID 0000-0002-9135-1003})\\
Conceptualization (equal), Writing -- original draft (equal), Writing -- review \& editing (equal)

\noindent\textbf{Ahmed Farag Ali} (\href{https://orcid.org/0000-0001-8944-6356}{ORCID 0000-0001-8944-6356})\\
Conceptualization (equal), Writing -- original draft (equal), Writing -- review \& editing (equal)

\end{document}